\documentclass[nofootinbib, aps, prd, a4paper, 10pt, superscriptaddress, eqsecnum, showkeys]{revtex4-2}
\usepackage[a4paper, top=2cm, bottom=2cm, left=2.5cm, right=2.5cm]{geometry}

\usepackage{amsmath}
\usepackage{amsfonts}
\usepackage{amsthm}
\usepackage{bm}
\usepackage{mathrsfs}
\usepackage{braket}

\usepackage{graphicx}
\usepackage{booktabs}

\usepackage{xcolor}
\usepackage[pdfusetitle]{hyperref}
\hypersetup{colorlinks = true, allcolors = blue}

\usepackage{orcidlink}

\begin{document}

\title{Early Dark Energy Realization from a Kination-modified Axion Model}
\author{V.K. Oikonomou\orcidlink{0000-0003-0125-4160}}
\email{voikonomou@gapps.auth.gr} \affiliation{Department of
Physics, Aristotle University of Thessaloniki, Thessaloniki 54124,
Greece} \affiliation{Center for Theoretical Physics, Khazar
University, 41 Mehseti Str., Baku, AZ-1096, Azerbaijan}

\begin{abstract}
In this work we present a phenomenological model of a $k$-essence
deformed axion, which contains non-canonical kinetic terms. The
model is engineered in such a way so that primordially and during
the inflationary regime, the canonical kinetic term dominates,
however during the late stages of the radiation domination era,
and prior to matter/radiation equality, the non-canonical kinetic
term dominates and in effect the axion develops an early dark
energy quintessential phase. We show numerically that this
scenario is realized and also we show that depending on the
initial conditions and the values of the free parameters, the
total equation of state parameter can deform smoothly from its
radiation domination value $w_{tot}=1/3$ to either the matter
domination value $w_{tot}=0$ or an early quintessential dark
energy value, which in turn deforms in an oscillating way to the
matter domination value $w_{tot}=0$. Thus this model shows that a
phenomenological realization of the axion early dark energy can be
achieved with non-canonical kinetic terms, however we did not
examine the clustering properties during the EDE deformation and
also the effects on the cosmic microwave background radiation, the
analysis stays at a qualitative level.
\end{abstract}

\maketitle

\section{Introduction}

The axion as a light scalar field is well studied in the field of
theoretical physics, due to its vast applications in astroparticle
and particle physics
\cite{Preskill:1982cy,Abbott:1982af,Dine:1982ah,Marsh:2015xka,Sikivie:2006ni,Raffelt:2006cw,Linde:1991km,Co:2019jts,Co:2020dya,Barman:2021rdr,Marsh:2017yvc,Odintsov:2019mlf,Nojiri:2019nar,Nojiri:2019riz,Odintsov:2019evb,Cicoli:2019ulk,Fukunaga:2019unq,Caputo:2019joi,maxim,Chang:2018rso,Irastorza:2018dyq,Anastassopoulos:2017ftl,Sikivie:2014lha,Sikivie:2010bq,Sikivie:2009qn,Caputo:2019tms,Masaki:2019ggg,Soda:2017sce,Soda:2017dsu,Aoki:2017ehb,Masaki:2017aea,Aoki:2016kwl,Obata:2016xcr,Aoki:2016mtn,Ikeda:2019fvj,Arvanitaki:2019rax,Arvanitaki:2016qwi,Arvanitaki:2014wva,Arvanitaki:2014dfa,Sen:2018cjt,Cardoso:2018tly,Rosa:2017ury,Yoshino:2013ofa,Machado:2019xuc,Korochkin:2019qpe,Chou:2019enw,Chang:2019tvx,Crisosto:2019fcj,Choi:2019jwx,Kavic:2019cgk,Blas:2019qqp,Guerra:2019srj,Tenkanen:2019xzn,Huang:2019rmc,Croon:2019iuh,Day:2019bbh,Odintsov:2020iui,Nojiri:2020pqr,Odintsov:2020nwm,Oikonomou:2020qah},
see also \cite{Semertzidis:2021rxs,Chadha-Day:2021szb} and
\cite{Buschmann:2021sdq} for an axion mass in the $\mu$eV range
and also \cite{BREAD:2021tpx} for an experimental proposal. The
axion as an ultralight scalar field is by far more flexible for
astroparticle physics phenomenology and even neutron star
applications \cite{Kavic:2019cgk} and black hole applications have
been proposed
\cite{Arvanitaki:2019rax,Arvanitaki:2016qwi,Arvanitaki:2014wva,Arvanitaki:2014dfa}.
In addition, apart from the misalignment axion models
\cite{Marsh:2015xka}, there exist also the kinetic axion models
\cite{Co:2019jts,Co:2020dya,Barman:2021rdr}, in which the axion
during inflation possesses a large kinetic energy. In this work we
aim to present a $k$-essence extended axion model, with the axion
being an ultralight scalar. In this theory, the axion Lagrangian
contains a non-canonical kinetic term which can affect the axion
dynamics significantly. The theory is engineered in such a way so
that primordially the non-canonical kinetic term reduces to the
canonical kinetic term, but during the radiation domination era,
well before the matter-radiation equality, the non-canonical term
dominates, and makes the axion develop an equation of state
parameter (EoS) of quintessential type. Thus the axion itself
develops an early dark energy (EDE) type EoS. However, in total
the EDE is not realized unless specific values of the free
parameters and initial conditions are used. Effectively, and
depending on the free parameters and the initial conditions, the
total EoS can deform continuously from its radiation domination
value $w_{tot}=1/3$ to either the matter dominated value
$w_{tot}=0$ or a quintessential EDE value. The aim of this work is
to simply present a model of axion that can realize such a
deformation, however we do not attempt to study the clustering
effects of this deformation, or the impact on the cosmic microwave
background (CMB) radiation. We mainly aim to showcase the
possibility that an $k$-essence extended axion model can realize
such a total EoS deformation. The importance of the EDE is
profound for the Hubble tension
\cite{Dai:2020rfo,He:2020zns,Nakai:2020oit,DiValentino:2020naf,Agrawal:2019dlm,Yang:2018euj,Ye:2020btb,Vagnozzi:2021tjv,
Desmond:2019ygn,OColgain:2018czj,Vagnozzi:2019ezj,
Krishnan:2020obg,Colgain:2019joh,Vagnozzi:2021gjh,Lee:2022cyh,Nojiri:2021dze,Krishnan:2021dyb,Ye:2020btb,Ye:2021iwa,Ye:2022afu},
and many works investigate the effects of an EDE on resolving the
Hubble tension
\cite{Kamionkowski:2022pkx,Poulin:2025nfb,Chaussidon:2025npr,Seto:2024cgo,Qu:2024lpx,Giare:2024akf,Forconi:2023hsj,
Efstathiou:2023fbn,McDonough:2023qcu,Adil:2023ara,Odintsov:2023cli,Cruz:2023lmn,Liu:2023nct,Goldstein:2023gnw,Poulin:2023lkg,
Lin:2022phm,Herold:2022iib,Murai:2022zur,McDonough:2022pku,Escudero:2022rbq,Reeves:2022aoi,Jiang:2022uyg,Smith:2022hwi,Niedermann:2021ijp,
Niedermann:2021vgd,Poulin:2021bjr,Ye:2021iwa,Jiang:2021bab,Karwal:2021vpk,Nojiri:2021dze,Freese:2021rjq,Tian:2021omz,Seto:2021xua,
Oikonomou:2020qah,CarrilloGonzalez:2020oac,Murgia:2020ryi,Smith:2020rxx,Niedermann:2020qbw,Ye:2020oix,Ivanov:2020ril,Niedermann:2020dwg,
Braglia:2020bym,Gogoi:2020qif,Chudaykin:2020acu,Hill:2020osr,Nojiri:2019fft,Sakstein:2019fmf,Niedermann:2019olb,DiValentino:2019ffd,
Poulin:2018cxd,CosmicVisions21cm:2018rfq,Hill:2018lfx,Karwal:2016vyq,Caprini:2016qxs,Rodrigues:2013iua,Batista:2013oca,Pettorino:2013ia,Maggiore:2011hw,
Calabrese:2011hg,Marsh:2011gr,Calabrese:2010uf,Hollenstein:2009ph,Xia:2009ys,Linder:2008nq,Doran:2006kp,Carter:2005sd,Bean:2001wt}.
Thus in this work, we simply show numerically that an axion EDE
can be produced by $k$-essence terms. Finally, we also investigate
numerically whether this $k$-essence scenario can be also produce
a viable inflationary era. As we show, the inclusion of an $R^2$
term has no effect on the axion EDE, however the inflationary era
is governed by $R^2$ gravity, as it was also shown in Ref.
\cite{Oikonomou:2022tux}.

\section{The Kination Axion Model}

In this section we shall discuss the theoretical framework of the
kination-modified axion model and how it is engineered to produce
an EDE era. The ordinary axion potential is of the form,
\begin{equation}\label{axionoriginal}
V(\phi)=m_a^2f_a^2\left(1-\cos\left(\frac{\phi}{f_a} \right)
\right)\, ,
\end{equation}
where $m_a$ is the axion mass and $f_a$ is the axion decay
constant. For this model, the primordial physics is well known
since, when the Hubble rate becomes comparable to the mass of the
axion $m_a\sim H$, the axion potential becomes approximately
$V(\phi)\sim \phi^{2}$ and the axion commences coherent
oscillations. At this point the axion redshifts as ordinary DM
$\rho_{\phi}(a)\sim a^{-3}$, and in some contexts it can be
combined with $R^2$ gravity and thus a unified theory is obtained
which produces successful inflation and at the same time DM is
described by the axion
\cite{Oikonomou:2022tux,Odintsov:2019mlf,Odintsov:2019evb,Oikonomou:2020qah}.
Notably, the axion without any kination corrections, is described
by a minimally coupled scalar field and thus it's energy density
redshifts as $a^{-3}$ for all the subsequent eras.
\begin{figure}
\centering
\includegraphics[width=18pc]{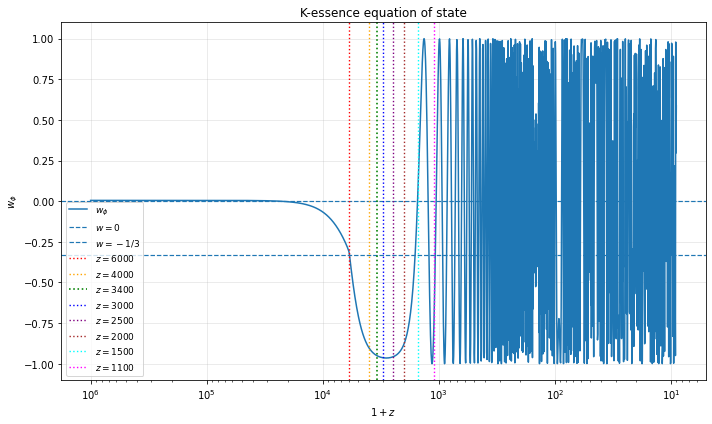}
\includegraphics[width=18pc]{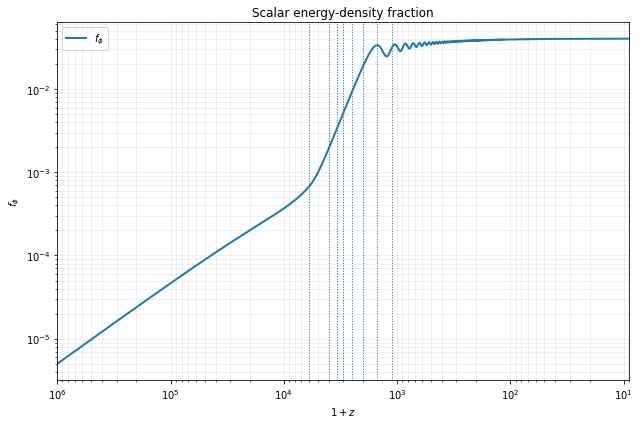}
\includegraphics[width=18pc]{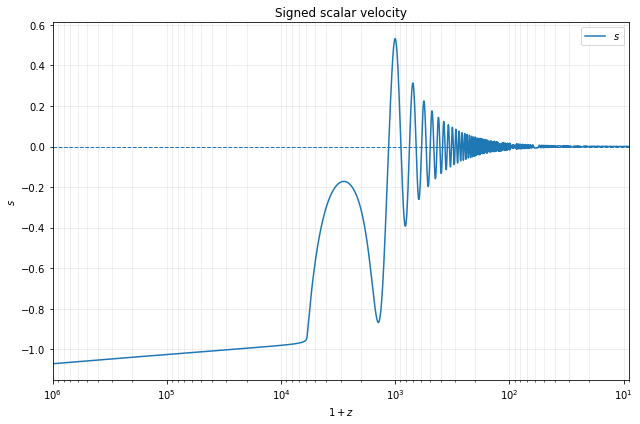}
\includegraphics[width=18pc]{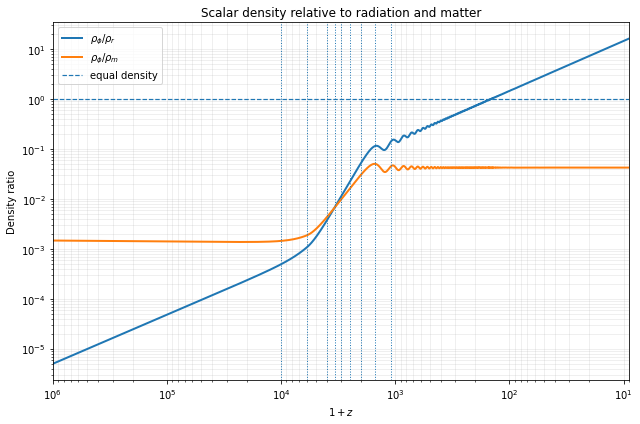}
\caption{Plots of the axion EoS $w_{\phi}$ (upper left plot), the
fraction $f_{\phi}(z)=\frac{\rho_{\phi}(z)}{\rho_{tot}(z)}$ (upper
right), the parameter $s$ defined in Eq. (\ref{variables}) (lower
left) and the fractions $\rho_m/\rho_{\phi}$ and
$\rho_{\phi}/\rho_r$ as functions of the redshift, for the set of
values of the free parameters (\ref{setofvalues}) and for the
initial condition (\ref{thei}).}\label{plot1}
\end{figure}
In this work we aim to produce an EDE era by using a kination
modified axion, which primordially oscillates around it's minimum
of the potential, then an EDE is produced at redshifts $z\sim
3400$ and after this sort EDE era, the axion commences
oscillations again. This short EDE era may suffice to change the
comoving sound horizon,
\begin{equation}\label{rssoundhorizon}
r_s=\int_{z_*}^{\infty}\frac{c_s(z)}{H(z)}\mathrm{d}z\, ,
\end{equation}
and thus offer an elegant resolution to the Hubble tension
\cite{Dai:2020rfo,He:2020zns,Nakai:2020oit,DiValentino:2020naf,Agrawal:2019dlm,Yang:2018euj,Ye:2020btb,Vagnozzi:2021tjv,
Desmond:2019ygn,OColgain:2018czj,Vagnozzi:2019ezj,
Krishnan:2020obg,Colgain:2019joh,Vagnozzi:2021gjh,Lee:2022cyh,Nojiri:2021dze,Krishnan:2021dyb,Ye:2020btb,Ye:2021iwa,Ye:2022afu}
because the CMB value of the Hubble rate would actually be larger.
The kination-modified axion action we propose has the following
form,
\begin{equation}\label{kineticaxionaction}
\mathcal{S}=\int
\sqrt{-g}\left(\frac{R}{2\kappa^2}+X\left(1+\left(\frac{X}{X_s}\right)^{\alpha-1}\right)-m_a^2f_a^2\left(1-\cos\left(\frac{\phi}{f_a}
\right) \right) \right)\, ,
\end{equation}
where $\kappa=1/M_p$ and $M_p$ is the reduced Planck mass,
$X=-\frac{1}{2}g^{\mu \nu}\partial_{\mu}\phi\partial_{\nu}\phi$,
while $X_s$ is an appropriate dimensionful parameter with
dimensions $[X_s]=[X]$ and also $\alpha=$even for consistency.
\begin{figure}
\centering
\includegraphics[width=18pc]{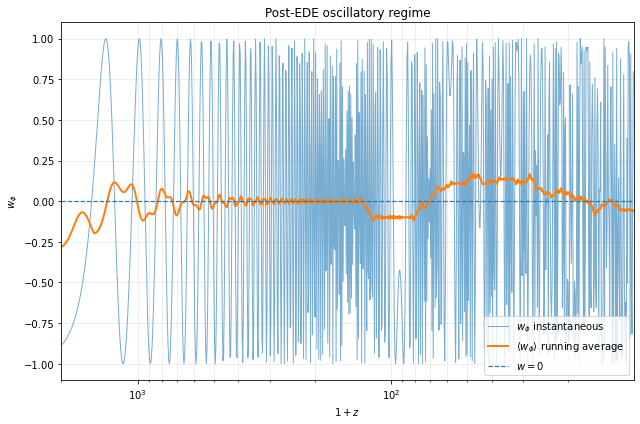}
\includegraphics[width=18pc]{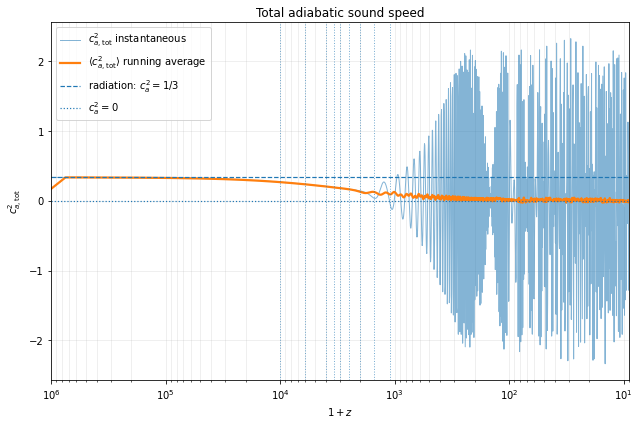}
\caption{The strong oscillation of the axion EoS for $z<3000$
(left plot), and the behavior of the axion adiabatic speed of
sound (right plot), for the parameter values (\ref{setofvalues})
and for the initial conditions (\ref{thei}).}\label{plot3}
\end{figure}
We shall introduce the dimensionless parameter
$\theta=\frac{\phi}{f_a}$ for convenience later on, and also
$V_0=m_a^2f_a^2$. For a Friedmann-Robertson-Walker (FRW) metric,
\begin{equation}\label{FRW}
\mathrm{d}s^2=-\mathrm{d}t^2+a(t)^2\sum_i \mathrm{d}x_i^2\, ,
\end{equation}
we have,
\begin{equation}\label{frwx}
X=\frac{\dot{\phi}^2}{2}\, .
\end{equation}
The derivative of the scalar potential with respect to the scalar
field is,
\begin{equation}\label{derivativeofscalarpot}
V_{,\phi}=\frac{V_0}{f_a}\sin \theta\, ,
\end{equation}
hence the model contains two distinct sectors, the periodic
potential determines the position of the scalar field in the field
space, and it provides a restoring force which causes the
oscillations. The other sector is a non-linear kinetic sector
which controls the way that the field responds dynamically to the
driving force which causes the oscillations, and this includes the
effective propagation speed. For our analysis it is also
convenient to introduce the dimensionless velocity variable $s$,
which we define it as follows,
\begin{equation}\label{variables}
\dot{\phi}=\sqrt{2 X_s}\,s\, ,
\end{equation}
thus we have $X=X_s\,s^2$ for a FRW metric. Therefore the
non-linear kinetic term can be written as
$\left(\frac{X}{X_s}\right)^{\alpha-1}=s^{2(\alpha-1)}$, so by
introducing $y=\left(\frac{X}{X_s}\right)^{\alpha-1}$, the kinetic
term in the Lagrangian reads
$K(X)=X\left(1+\left(\frac{X}{X_s}\right)^{\alpha-1}\right)=X(1+y)$.
The parameter $s$ is signed, which means that it can account for
changes in the direction of the scalar field in the field space.
Indeed, the scalar field might pass through points at which the
velocity is equal to zero $\dot{\phi}$, but instead if we used $X$
directly, the changes in motion would lost because $X$ contains
$\dot{\phi}^2$, but using $s$ once can identify that when $s>0$
the velocity is positive $\dot{\phi}>0$ and when $s<0$ we have
$\dot{\phi}<0$. The scalar trajectory thus is marked by the zeroes
of the parameter $s$. This feature will prove useful when we will
consider the numerical integration of the field equations. For the
theory at hand, the energy density of the scalar field reads,
\begin{equation}\label{energydens}
\rho_{\phi}=2 X P_{,X}-P(X,\phi)\, ,
\end{equation}
\begin{equation}\label{pressure}
P_{\phi}=X(1+y)-V(\phi)\, ,
\end{equation}
where $P(X,\phi)=X(1+y)-V(\phi)$ is the kinetic Lagrangian, and
the corresponding EoS parameter $w_{\phi}$ is thus,
\begin{equation}\label{eiosparameterphi}
w_{\phi}=\frac{X(1+y)-V}{X(1+(2\alpha-1)y)+V}\, .
\end{equation}
\begin{figure}
\centering
\includegraphics[width=25pc]{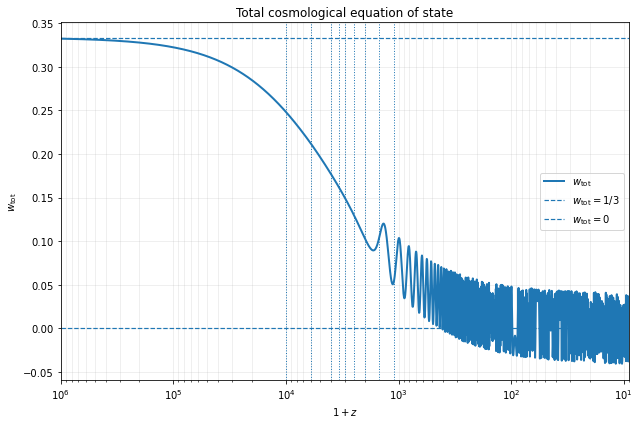}
\caption{The behavior of the total EoS parameter $w_{tot}$ as a
function of the redshift for the parameter values
(\ref{setofvalues}) and for the initial conditions
(\ref{thei}).}\label{plot2}
\end{figure}
The model above has two distinct evolutionary regimes, firstly for
$X\ll X_s$ one has $y\ll 1$ and therefore in this regime ones has
$K(X)\sim X$ thus the theory is a canonical axionic theory. On the
other had, for kination dominated regime, $X\gg X_s$, we have
$K(X)=\frac{X^{\alpha}}{X_s^{\alpha-1}}$. The standard $k$-essence
sound wave speed $c_s^2$ is defined as follows,
\begin{equation}\label{soundwavespeed}
c_s^2=\frac{P_{,X}}{P_{,X}+2XP_{,XX}}\, ,
\end{equation}
thus for the case at hand we have,
\begin{equation}\label{soundswavemodel}
c_s^2=\frac{1+\alpha y}{1+\alpha(2\alpha-1)y}\, ,
\end{equation}
so in the canonical limit we have $c_s^2=1$ while in the kinetic
dominated regime $c_s^2=\frac{1}{2\alpha-1}$. Thus the model by
construction can generate a canonical axion scalar field theory
and a kination dominated axion regime. At this point let us note
that the sound wave speed is not identical with the adiabatic
sound speed we will discuss later on, the one appearing above as
$c_s^2$ is the sound wave speed of the scalar perturbations for
the kination scalar field theory. For the stability of the theory,
one must require that $P_{,X}>0$ and,
\begin{equation}\label{stability}
P_{,X}+2XP_{,XX}>0\, ,
\end{equation}
in order to avoid gradient instabilities in the propagation of the
perturbations. For the case at hand we have $P_{,X}=1+\alpha y$
and also,
\begin{equation}\label{pertubrcheck}
P_{,X}+2 X P_{,XX}=1+\alpha (2\alpha-1)y>0\, ,
\end{equation}
thus the sound wave speed of the scalar perturbations $c_s^2>0$
and no gradient instabilities occur. However, there is
additionally the adiabatic sound speed defined by,
\begin{equation}\label{adiabaticpressure}
c_a^2=\frac{P^{'}_{tot}}{\rho^{'}_{tot}}\, ,
\end{equation}
where the ``prime'' indicates differentiation with respect to the
$e$-foldings number and $P_{tot}$ and $\rho_{tot}$ are the total
pressure and the energy density of all the fluids present,
including the axion field.
\begin{figure}
\centering
\includegraphics[width=41pc]{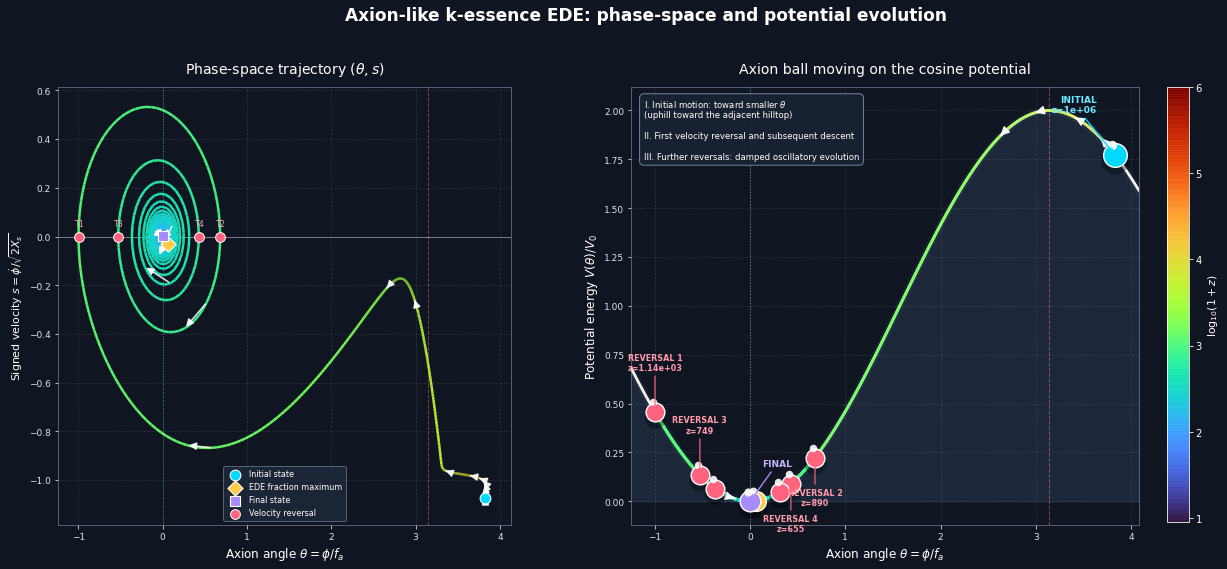}
\caption{The phase space behavior of the axion field in the
$(s,\theta)$ plane (left plot) and the pictorial demonstration of
the axion movement in the axion potential (right plot for the
parameter values (\ref{setofvalues}) and for the initial
conditions (\ref{thei}).}\label{plot4}
\end{figure}
For the field equations, we take into account the scalar field,
the radiation and matter perfect fluids and in addition the
contribution of a cosmological constant, so the Friedmann equation
reads,
\begin{equation}\label{friedmannequn}
3H^2=\kappa^2\left(\rho_r+\rho_{\phi}+\rho_m+\rho_{\Lambda}\, ,
\right)\, ,
\end{equation}
where $\rho_r$, $\rho_{m}$ redshift as $\rho_r=\rho_{0r}a^{-4}$
and $\rho_{m}=\rho_{0m}a^{-3}$ and
$\rho_{\Lambda}=\rho_{\Lambda_0}$. The present day density
parameters are $\Omega_{m0}=0.315$, $\Omega_{r0}=9.2\times
10^{-5}$ and $\Omega_{\Lambda_0}=1-\Omega_{m0}-\Omega_{r0}$. For
the numerical integration of the field equations we shall use the
$e$-foldings number $N=\ln a$ which with respect to the redshift
becomes $N=-\ln (1+z)$. The field equation for the scalar field
is,
\begin{equation}\label{fieldequationscalarfield}
\left(P_{,X}+2XP_{,XX}
\right)\ddot{\phi}+3HP_{,X}\dot{\phi}+V_{,\phi}=0\, ,
\end{equation}
while the variable $\theta$ defined earlier, satisfies,
\begin{equation}\label{thetaevo}
\frac{\mathrm{d}\theta}{\mathrm{d}N}=\frac{\sqrt{2X_s}}{f_aH}s\, ,
\end{equation}
and the parameter $s$ satisfies,
\begin{equation}\label{sevolution}
\frac{\mathrm{d}s}{\mathrm{d}N}=-\frac{3P_{,X}s}{1+\alpha(2\alpha-1)y}-\frac{V_{,\theta}}{f_aH\sqrt{2X_s}(1+\alpha(2\alpha-1)y)}\,
.
\end{equation}
The above two equations, namely (\ref{thetaevo}) and
(\ref{sevolution}) will be used during the numerical integration
that will follow. Regarding the initial conditions, the
integration will begin at $z_i=10^{6}$, so deeply in the radiation
domination era, and will end at a particularly low redshift
$z_i=8$. Also we choose the initial value of $\theta$ as,
\begin{equation}\label{thei}
\theta_i=0.9\pi+1=3.82743\, ,
\end{equation}
while the maximum of the periodic axion potential occurs at
$\theta=(2n+1)\pi$, hence the nearest maximum to the chosen
initial condition (\ref{thei}) occurs at $\theta=\pi$ and the
initial displacement from the top is $\theta_i-\pi\sim 0.68584$.
Hence, the axion is not initially at the top of the potential, but
it descents and rolls slowly from the top. Now regarding the
initial fraction of the scalar field we have,
\begin{equation}\label{finitialscalarfield}
f_{initial}=\frac{\rho_{i,\phi}}{\rho_{i,m}+\rho_{i,r}+\rho_{i,\Lambda}}=5\times
10^{-6}\, ,
\end{equation}
and we also have,
\begin{equation}\label{rhofi}
\rho_{i,\phi}=\frac{f_{initial}}{1-f_{initial}}\left(\rho_{i,m}+\rho_{i,r}+\rho_{i,\Lambda}
\right)\, .
\end{equation}
The code we will develop uses and solves the condition
(\ref{finitialscalarfield}) numerically and searches for the root
$\rho(s_i,\theta_i)-\rho_{\phi, i}=0$ and selects the sign $s_i<0$
which is the initial direction of the field in the field space.
The evolution that follows is not designed, but it is fully
determined by solving the non-linear scalar field evolution in the
field space. Initially, the scalar field is positioned very close
to the maximum of its potential at $\theta=\pi$ and it is scalar
field dominated.
\begin{figure}
\centering
\includegraphics[width=18pc]{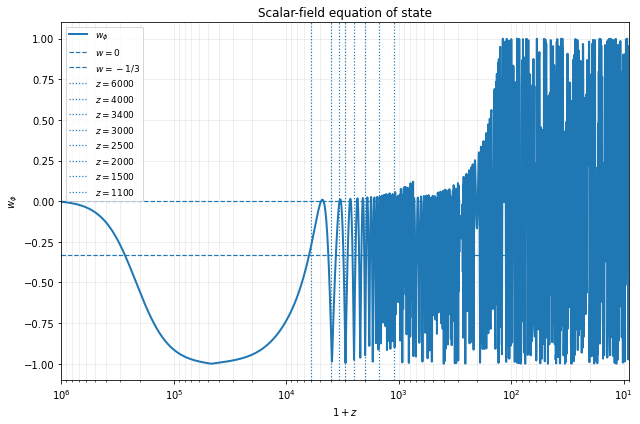}
\includegraphics[width=18pc]{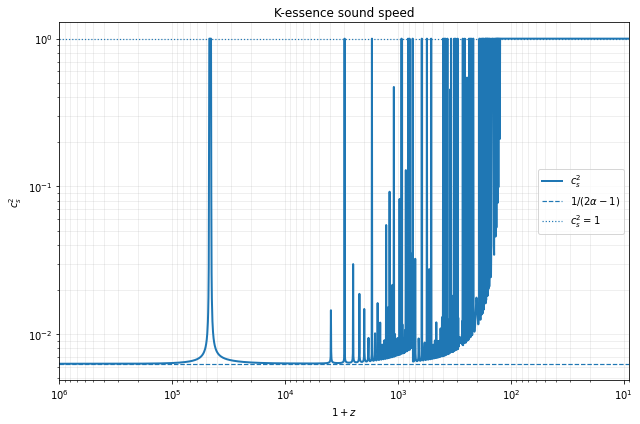}
\includegraphics[width=18pc]{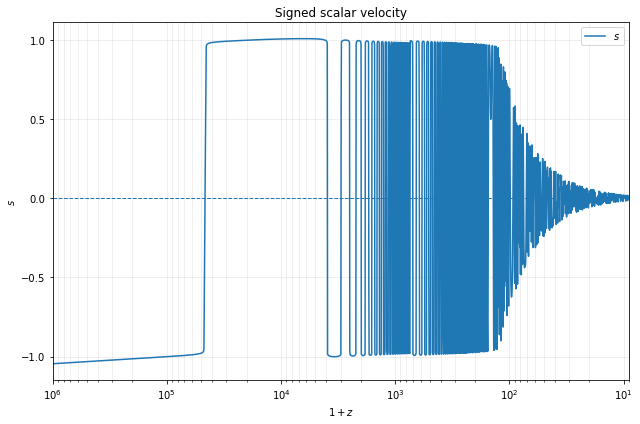}
\includegraphics[width=18pc]{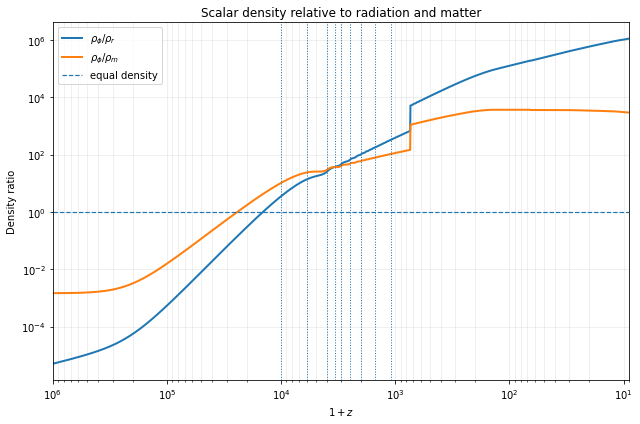}
\caption{Plots of the axion EoS $w_{\phi}$ (upper left plot), the
adiabatic sound speed (upper right), the parameter $s$ defined in
Eq. (\ref{variables}) (lower left) and the fractions
$\rho_m/\rho_{\phi}$ and $\rho_{\phi}/\rho_r$ as functions of the
redshift (lower right), for the set of values of the free
parameters (\ref{setofvalues1}) and for the initial condition
(\ref{initialconditions2}).}\label{plot5}
\end{figure}
However, the scalar field is not stationary since the derivative
of the scalar field is non-zero $V_{,\theta_i}=V_0\sin \theta_i$
and hence the potential acts as a restoring force, with the
initial value $\sin \theta_i<0$ we have $V_{,\theta_i}<0$ thus the
force pushes the axion toward increasing $\theta$. Since we choose
$s_i<0$, the scalar field initially moves in the opposite
direction of the instantaneous force and the non-linear
cosmological dynamics take over the evolution. At early times when
the integration starts, the scalar field energy is subdominant
$f_{\phi}(z_i)\ll 1$, with,
\begin{equation}\label{fractionofscalarfieldenergies}
f_{\phi}(z)=\frac{\rho_{\phi}(z)}{\rho_{tot}(z)}\, ,
\end{equation}
thus the radiation controls the evolution and total EoS parameter
is $w_{r}=1/3$. However, as the Hubble damping becomes less
effective, the axion rolls away from its initial position, with
its kinetic energy being increased and the non-linear part of
$K(X)$ starts to dominate the non-linear dynamical evolution. Thus
the fraction of the scalar field energy density over the total
energy density (\ref{fractionofscalarfieldenergies}) is increased
and thus the scalar field may dominate or contribute significantly
to the evolution. We shall use the fraction of Eq.
(\ref{fractionofscalarfieldenergies}) as an EDE quantification
parameter. Finally, once the scalar field rolls significantly from
the potential maximum, the potential starts to dominate again and
the restoring force of it causes the field to reverse sequentially
its direction, thus the scalar field starts to oscillate, with an
averaged EoS parameter $\langle w_{\phi} \rangle=0$, at which
point the energy density of the axion again redshifts as
$\rho_{\phi}\sim a^{-3}$. This will result to an oscillating EoS
with average $\langle w_{\phi} \rangle=0$.
\begin{figure}
\centering
\includegraphics[width=25pc]{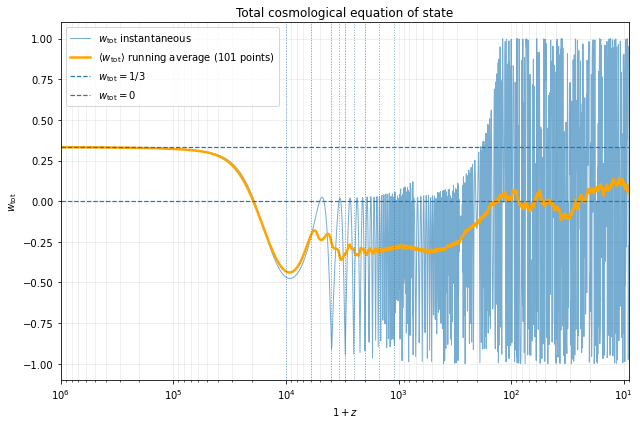}
\caption{The behavior of the total EoS parameter $w_{tot}$ as a
function of the redshift for the parameter values
(\ref{setofvalues1}) and for the initial conditions
(\ref{initialconditions2}).}\label{plot6}
\end{figure}
The aim in this work is to solve the field equations for the
k-essence extended axion field numerically and then investigate
how the system results to an EDE era around $z\sim 3400$. The
system of equations that will be solved numerically is composed by
Eqs. (\ref{thetaevo}) and (\ref{sevolution}), which are coupled
differential equations of first order of the following form,
\begin{equation}\label{eqnum1}
\frac{\mathrm{d}s}{\mathrm{d}N}=F_s(N,s,\theta)\, ,
\end{equation}
\begin{equation}\label{eqnum2}
\frac{\mathrm{d}\theta}{\mathrm{d}N}=F_{\theta}(N,s,\theta)\, ,
\end{equation}
and the Hubble parameter satisfies,
\begin{equation}\label{hubblen}
H(N)=\sqrt{\kappa^2\frac{\rho_m(N)+\rho_r(N)+\rho_{\Lambda}+\rho_{\phi}(N)}{3}}\,
.
\end{equation}
For the numerical integration we will use a high-order DOP853
algorithm, very accurate for stiff systems, with tolerances
$r_{tol}=3\times 10^{-7}$ and $a_{tol}=10^{-10}$ with the maximum
$e$-foldings step $\Delta N_{max}=0.1$ and a sample grid
$N_{grid}=2000$. The numerical code does not only solve the system
of the coupled differential equations, but takes care of several
features of the evolution and uses several diagnostics, and we
will present several outcomes of the analysis hereafter. For the
numerical analysis, and for demonstrational purposes, we shall
choose the following set of values for the free parameters,
\begin{equation}\label{setofvalues}
\alpha=80\,,\,\,\,X_s=1.7\times
10^{-3}\mathrm{eV}^4,\,\,\,m_a=4\times
10^{-28}\mathrm{eV},\,\,\,f_a=9.7\times 10^{25}\mathrm{eV}\, ,
\end{equation}
in addition to the initial conditions (\ref{thei}) and
(\ref{finitialscalarfield}). Also we shall further use another set
of free parameters,
\begin{equation}\label{setofvalues1}
\alpha=80\,,\,\,\,X_s=1.7\times
10^{-1}\mathrm{eV}^4,\,\,\,m_a=4\times
10^{-25}\mathrm{eV},\,\,\,f_a=9\times 10^{25}\mathrm{eV}\, ,
\end{equation}
and the initial condition,
\begin{equation}\label{initialconditions2}
\theta_i=0.9\pi+0.5\, .
\end{equation}
Let us now present the results of our numerical analysis and we
discuss the outcomes in some detail. As we will show, the
non-canonical kinetic term for the axion field can realize several
phenomenological behaviors of the total EoS, depending strongly on
the initial conditions of the axion field, its mass, the axion
decay constant and also the parameter $X_s$. In Fig. \ref{plot1}
we present the plots of the axion EoS $w_{\phi}$ (upper left
plot), the fraction
$f_{\phi}(z)=\frac{\rho_{\phi}(z)}{\rho_{tot}(z)}$ (upper right),
the parameter $s$ defined in Eq. (\ref{variables}) (lower left)
and the fractions $\rho_m/\rho_{\phi}$ and $\rho_{\phi}/\rho_r$ as
functions of the redshift. As it can be seen in the upper left
plot, the axion field develops a DE-like EoS, of quintessential
form, for the redshift range $z\sim 4000-3000$, and after that its
EoS strongly oscillates around the value $\langle
w_{\phi}\rangle=0$. This strong oscillation for the axion EoS
after its EDE incident, for $z<3000$ can also be seen in the left
plot of Fig. \ref{plot3}, while in the right plot of Fig.
\ref{plot3} we can see the behavior of the axion adiabatic speed
of sound. Also, in Fig. \ref{plot2} we present the behavior of the
total EoS parameter $w_{tot}$ as a function of the redshift. As it
can be seen in Fig. \ref{plot2} the total EoS deforms smoothly
from the radiation domination value $w_{tot}=1/3$ to the matter
domination value $w_{tot}=0$. However, EDE is not realized for the
set of values (\ref{setofvalues}) and for the initial conditions
(\ref{thei}).
\begin{figure}
\centering
\includegraphics[width=41pc]{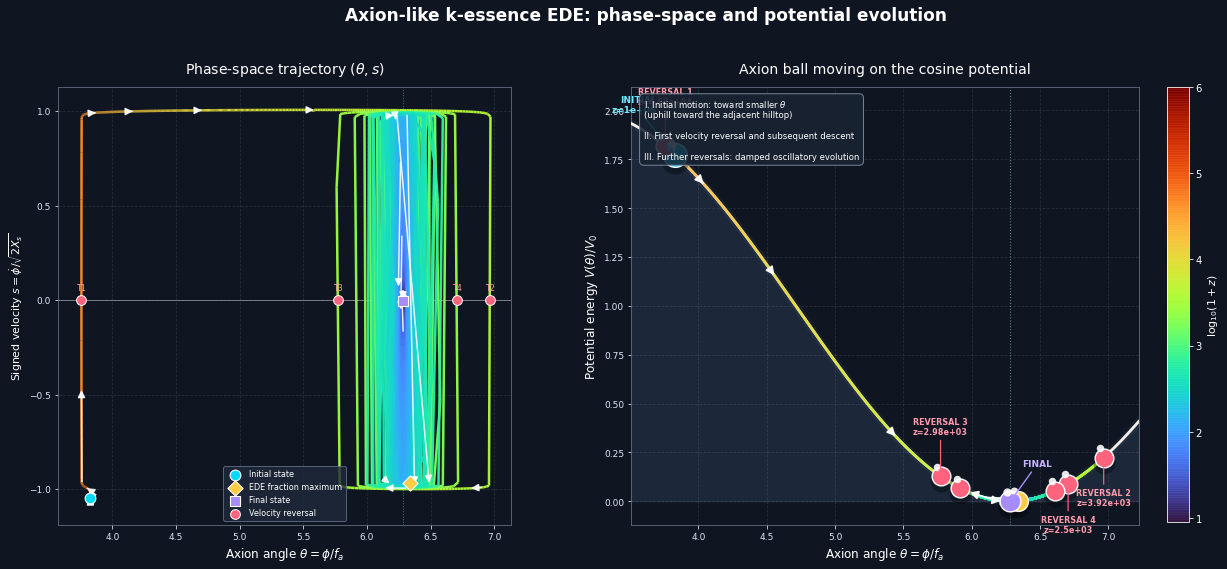}
\caption{The phase space behavior of the axion field in the
$(s,\theta)$ plane (left plot) and the pictorial demonstration of
the axion movement in the axion potential (right plot for the
parameter values (\ref{setofvalues1}) and for the initial
conditions (\ref{initialconditions2}).}\label{plot7}
\end{figure}
Nevertheless this is an issue which is strongly controlled by the
initial conditions and the values of the free parameters, so as we
show shortly, the EDE can be realized globally for a different set
of free parameters and for different initial conditions in this
context. Before getting to that, in Fig. \ref{plot4} we present
the phase space behavior of the axion field in the $(s,\theta)$
plane (left plot) and a pictorial demonstration of the axion
movement in the axion potential (right plot). As it can be seen in
the right plot of Fig. \ref{plot4}, the axion starts with a
velocity and goes on the maximum of the potential at $\theta=\pi$,
from which it rolls downhill and finally oscillates around its
minimum. The turning points of its velocity are also highlighted
with red colored balls. Now the phenomenological picture changes
entirely if we change the values of the free parameters and the
initial conditions. In Fig. \ref{plot5} we present the plots of
the axion EoS $w_{\phi}$ (upper left plot), the adiabatic sound
speed (upper right), the parameter $s$ defined in Eq.
(\ref{variables}) (lower left) and the fractions
$\rho_m/\rho_{\phi}$ and $\rho_{\phi}/\rho_r$ as functions of the
redshift (lower right), for the parameter values
(\ref{setofvalues1}) and the initial condition
(\ref{initialconditions2}). As it can be seen in the upper left
plot, the axion field develops a DE-like EoS, of quintessential
form, for a wider redshift range compared to the previous
scenario, and after that its EoS eventually strongly oscillates
around the value $\langle w_{\phi}\rangle=0$. Also, in Fig.
\ref{plot6} we present the behavior of the total EoS parameter
$w_{tot}$ as a function of the redshift. As it can be seen in Fig.
\ref{plot6} the total EoS deforms smoothly from the radiation
domination value $w_{tot}=1/3$, to an EDE value, and then it
deforms to the matter domination value $w_{tot}=0$. The situation
is problematic because the deformation to the matter domination is
prolonged, and this could affect the clustering during the matter
domination era and the CMB physics, but this is a demonstrational
figure, not a scenario that actually can be used directly for
successful phenomenology.
\begin{figure}
\centering
\includegraphics[width=18pc]{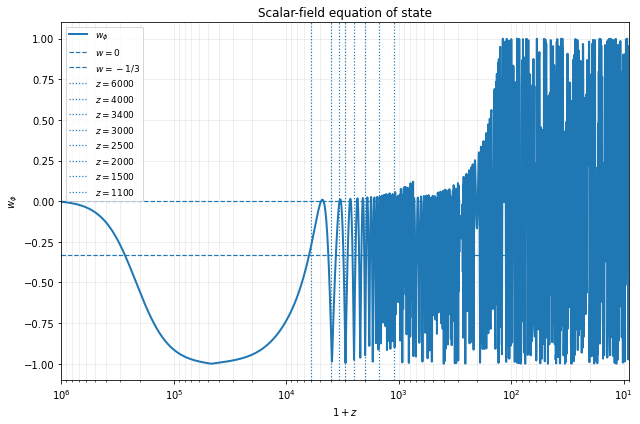}
\includegraphics[width=18pc]{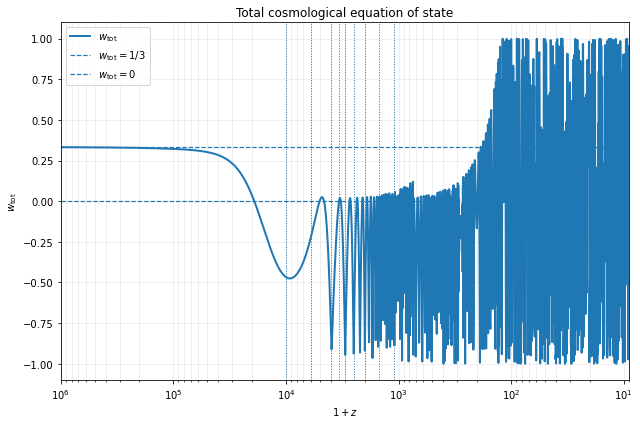}
\includegraphics[width=18pc]{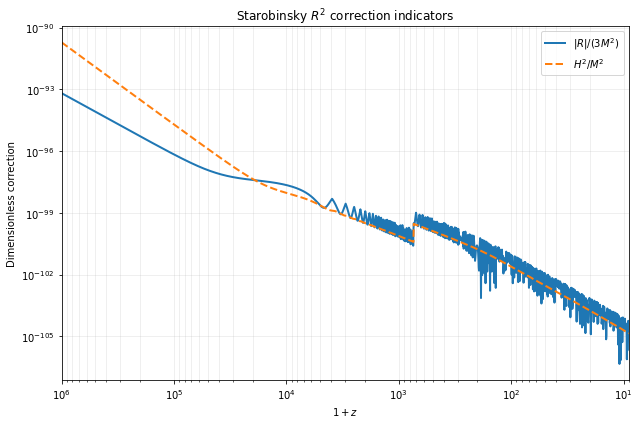}
\caption{The $k$-essence axion EoS parameter (upper left), the
total EoS parameter $w_{tot}$ (upper right) and the curvature
magnitude (bottom plot) as a function of the
redshift.}\label{plot8}
\end{figure}
We aimed to show how the change in the free parameter values and
the initial conditions can deform the total EoS in the presence of
a non-canonical axion term. Finally, in Fig. \ref{plot7} we
present the phase space behavior of the axion field in the
$(s,\theta)$ plane (left plot) and a pictorial demonstration of
the axion movement in the axion potential (right plot) for the
parameter values (\ref{setofvalues1}) and the initial condition
(\ref{initialconditions2}). As it can be seen in the right plot of
Fig. \ref{plot7}, the axion starts with a velocity and rolls
towards the minimum of the potential and finally oscillates around
its minimum. The turning points of its velocity are also
highlighted with red colored balls.

Now it is tempting to try to investigate whether the present
extended axion scenario can be combined with an inflationary
scenario in order to have a unified picture of inflation and EDE.
Unfortunately for the values of the mass of the axion and the
axion decay constant, it is impossible to obtain a viable
inflationary era. However, due to the fact that primordially, the
extended axion theory has a canonical kinetic term $\sim X$, it
can be combined with an $R^2$ gravity, so the full action reads,
\begin{equation}\label{kineticaxionaction1fr}
\mathcal{S}=\int
\sqrt{-g}\left(\frac{F(R)}{2\kappa^2}+X\left(1+\left(\frac{X}{X_s}\right)^{\alpha-1}\right)-m_a^2f_a^2\left(1-\cos\left(\frac{\phi}{f_a}
\right) \right) \right)\, ,
\end{equation}
with,
\begin{equation}\label{starobinsky}
F(R)=R+\frac{1}{M^2}R^2\, ,
\end{equation}
and $M=10^{22}$eV the phenomenological value for the Starobinsky
model. This axion/$R^2$ model was studied in
\cite{Oikonomou:2022tux} and it was shown that an $R^2$ inflation
era is realized for a canonical axion kinetic term. However, when
the non-canonical kinetic term dominates at later times, it is
tempting to see whether the phenomenological EDE realization
persists. We included an $R^2$ term in our numerical analysis for
the set of parameter values (\ref{setofvalues1}) and the initial
condition (\ref{initialconditions2}) and the results of the
analysis are presented in Fig. \ref{plot8}, where we present the
$k$-essence axion EoS parameter (upper left), the total EoS
parameter $w_{tot}$ (upper right) and the curvature magnitude
(bottom plot) as a function of the redshift. As it can be seen,
the phenomenology is unaffected by the $R^2$ term during this
epoch, thus we have an interesting unification scheme of the $R^2$
inflation epoch and the kinetic axion generated EDE epoch.

\section{Conclusions}

We considered a $k$-essence modified axion theory with an
ultralight axion potential and non-canonical polynomial terms. The
model by construction gave primordially a canonical kinetic term
to the axion, and this lasts until the radiation domination era
before the matter/radiation equality, at which point the
non-linear kinetic term dominates the axion evolution. As a
result, the axion EoS becomes quintessential and thus the axion
acts as an EDE fluid. However the total EoS does not behave as
quintessential EDE by construction. This strongly depends on the
initial conditions and the values of the free parameters of the
theory, so for some choices the total EoS continuously deforms
from the radiation domination value $w_{tot}=1/3$ to the matter
domination value $w_{tot}=0$, but for some other choices of the
free parameters and initial conditions the total EoS continuously
deforms from $w_{tot}=1/3$ to an EDE value, which in turn
continuously deforms to the matter domination value, which is
strongly oscillating and averages to $\langle w_{tot} \rangle =0$.
However we did not examine the clustering properties during this
EDE epoch, nor the effects that it could have on the CMB. Our aim
was mainly phenomenological to show that a $k$-essence axion might
describe such an EDE deformation in the total EoS. Finally, by
including an $R^2$ term we showed that the numerical results of
the $k$-essence axion are unaffected during the radiation
domination era, however the $R^2$ term affects the inflationary
era and drives inflation, while at this era the axion is
subdominant.

\end{document}